\documentclass[preprint]{aastex62}  

\begin{document}

                           % The preamble begins here.
\title{Discovery of an Atira Class Venus Co-orbital Asteroid: 2026 LO4}
%\correspondingauthor{Scott S. Sheppard}
%\email{ssheppard@carnegiescience.edu}

\author[0000-0003-3145-8682]{Scott S. Sheppard} %Ready to Submit
\affil{Earth and Planets Laboratory, Carnegie Science, 5241 Broad Branch Rd. NW, Washington, DC 20015, USA, ssheppard@carnegiescience.edu}

\author[0000-0002-7058-0413]{Marco Fenucci}
\affil{ESA NEO Coordination Centre, Largo Galileo Galilei, 1, 00044 Frascati (RM), Italy}

\author[0000-0001-7895-8209]{Marco Micheli} %Ready to Submit
\affil{ESA NEO Coordination Centre, Largo Galileo Galilei, 1, 00044 Frascati (RM), Italy}

\author[0000-0000-0000-0000]{Laura Faggioli}
\affil{ESA NEO Coordination Centre, Largo Galileo Galilei, 1, 00044 Frascati (RM), Italy}

\author[0000-0003-0773-1888]{David J. Tholen} %Ready to Submit
\affil{Institute for Astronomy, University of Hawai'i, Honolulu, HI 96822, USA}

\author[0000-0002-1506-4248]{Audrey Thirouin} %Ready to Submit
\affil{Lowell Observatory, 1400 W Mars Hill Road, Flagstaff, AZ 86001, USA}

\author[0000-0002-1576-1676]{Barry F. Madore}
\affil{The Observatories, Carnegie Science, 813 Santa Barbara St., Pasadena, CA 91101, USA}
  
\author[0000-0003-3339-8820]{Kayla Owens}
\affil{Department of Astronomy \& Astrophysics, University of Chicago, 5640 S. Ellis Ave., Chicago, IL 60637, USA }

\author[0000-0002-0143-9440]{Toni Santana-Ros} %Ready to Submit
\affil{Departamento de F\'isica, Ingenier\'ia de Sistemas y Teor\'ia de la Se\~nal, Universidad de Alicante, Carr. de San Vicente del Raspeig, s/n, 03690 San Vicente del Raspeig, Alicante, Spain}
\affil{Institut de Ci\'encies del Cosmos (ICCUB), Universitat de Barcelona (IEEC-UB), Carrer de Mart\'i i Franqu\'es, 1, 08028, Barcelona, Spain}

\author[0000-0002-4928-4003]{Arjun Dey}
\affil{NSF NOIRLab, 950 N. Cherry Ave., Tucson, AZ 85719, USA}
 
\author[0000-0002-5042-5088]{David Schlegel}
\affil{Lawrence Berkeley National Laboratory, 1 Cyclotron Rd., Berkeley, CA 94720, USA}
  
\author[0000-0002-5854-7426]{Swayamtrupta Panda}
\affil{International Gemini Observatory/NSF NOIRLab, Casilla 603, La Serena, Chile}
  
\author[0000-0003-4432-5037]{Konstantina Boutsia}
\affil{Cerro Tololo Inter-American Observatory/NSF NOIRLab, Casilla 603, La Serena, Chile}

\author[0009-0009-8274-441X]{Anniek Gloudemans}
\affil{NSF NOIRLab, Gemini Observatory, 670 N A'ohoku Place, Hilo, HI 96720, USA}

\author[0000-0001-6455-9135]{Alfredo Zenteno} %Ready to Submit
\affil{Cerro Tololo Inter-American Observatory/NSF NOIRLab, Casilla 603, La Serena, Chile}

\author[0000-0001-6952-9349]{Olivier R. Hainaut} %Ready to Submit
\affil{European Southern Observatory, Karl-Schwarzschild-Stra$\beta$e 2, 85748 Garching-bei-Munchen, Germany}

\begin{abstract}  % Produces abstract

Asteroid 2026 LO4 is the first known object that is co-orbital with
Venus with a low to moderate eccentricity of 0.19, making it a rare
Atira type asteroid that does not cross Earth's or Mercury's
orbit. This is unlike the other known co-orbitals of Venus that all
have high eccentricities and cross both Mercury's and Earth's
orbit. 2026 LO4 is in a horseshoe-quasi-satellite type orbit that has
a libration resonance angle with Venus that takes about 350 years for
each cycle. The dynamical lifetime of 2026 LO4 in its current
co-orbital configuration with Venus is over 250\,000 years, which is
longer than most other more eccentric Venus co-orbital asteroids. In a
few 100 kyrs, when the argument of perihelion is near 90 deg, the
orbital stability becomes less certain as close approaches to Venus
are possible, but actual close encounters may not happen or be
significant. 2026 LO4 could be a stable Venus co-orbital for well
over 1 Myr, as over 70\% of clones are stable for this period of time.
With an absolute magnitude of 19.0 mags and assuming a moderate
albedo, 2026 LO4 is about 600 meters in size. Depending on the true
albedo, 2026 LO4 could be the largest known Venus co-orbital, with
only (322756) 2001 CK32 of similar size as all other Venus co-orbitals
are likely significantly smaller.

\end{abstract}

\section{Introduction}

2026 LO4 was found near Venus during the ongoing twilight asteroid
survey using the Dark Energy Camera (DECam) on the National Science
Foundation (NSF) Blanco 4 meter telescope in Chile (Sheppard et
al. 2022). The space near and interior to Venus' orbit has not been
well searched to date for faint asteroids since the glare of the Sun
makes it hard to obtain deep images in this region. Venus has no known
satellites (Sheppard \& Trujillo 2009). Some 21 objects are believed
to be in co-orbital configurations with Venus (Mikkola et al. 2004;
Morais \& Morbidelli 2006; de la Fuente Marcos \& de la Fuente Marcos
2017; Carruba et al. 2024,2025a,2025b,2026; Pan \& Gallardo
2025). These co-orbital asteroids are in a 1:1 mean-motion resonance
with Venus for short periods of time. The main types of 1:1 orbits
with Venus can be Trojan or tadpole type asteroids that are in the
stable Lagrangian regions leading and trailing a planet,
quasi-satellites that stay near the planet throughout their orbit, and
horseshoe orbits that have the object travel between the Lagrangian
regions (Morais \& Morbidelli 2006; Carruba et al. 2024). 2025 TV10
has a lower semi-major axis compared to other likely Venus co-orbitals
and Carruba et al. (2026) suggest it is just outside a Venus
resonance, which they call a sticking orbit, as its resonance angle
does not consistently librate with Venus and mostly just circulates
with Venus, though it is still influenced by the resonance.

\begin{figure}
\epsscale{0.4}
\centerline{\includegraphics[angle=180,totalheight=0.4\textheight]{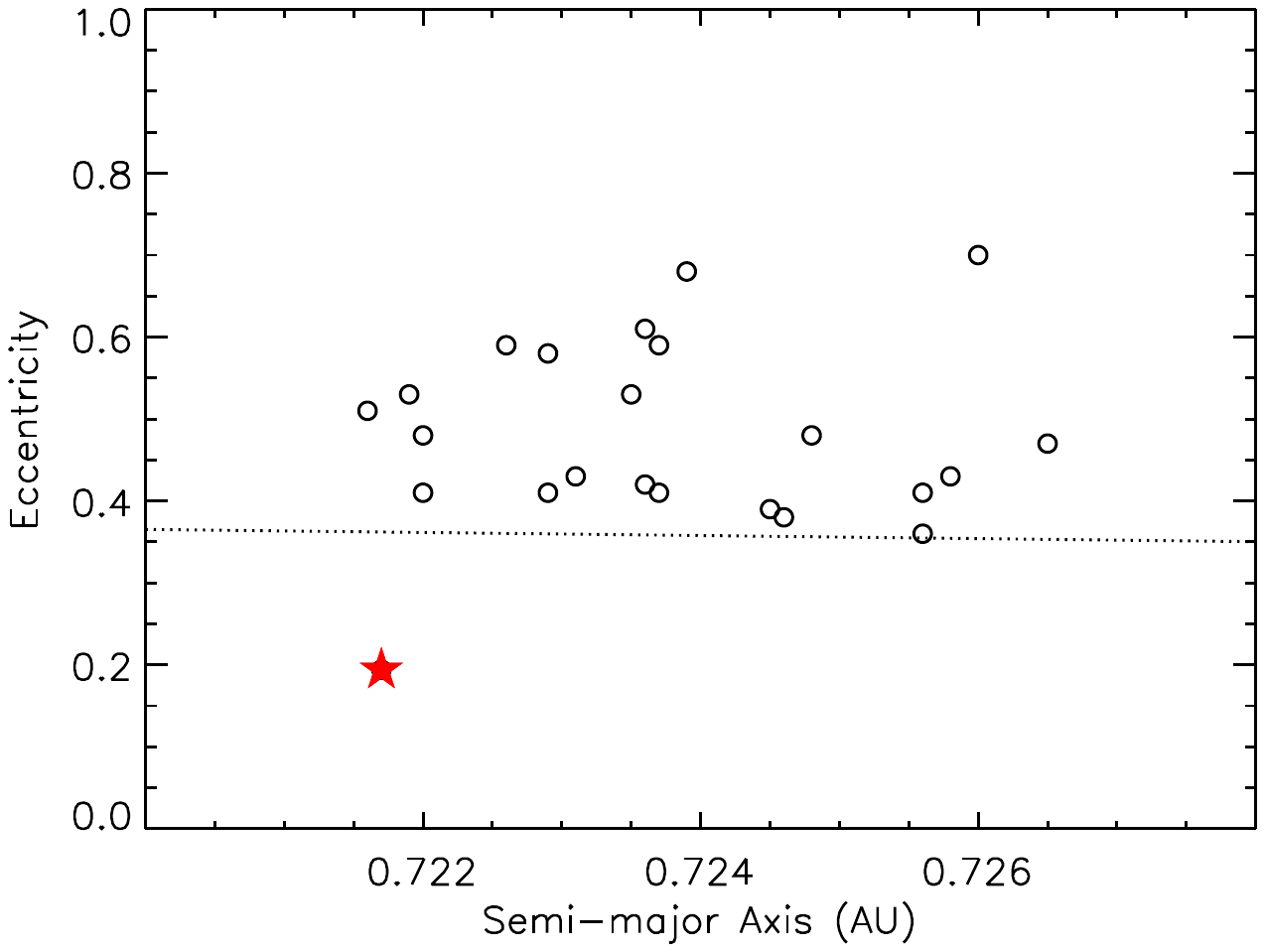}}
%\vspace{-1.4in}
\caption{The semi-major axis versus eccentricity for objects believed
  to be 1:1 co-orbitals of Venus. 2026 LO4 shown by the red star is on
  the lower end of the semi-major axes distribution of objects thought
  to be co-orbitals with Venus and has a much lower eccentricity.
  Objects above the dotted line cross Earth's orbit, of which only
  2026 LO4 does not. We omit 2025 TV10 which does not appear to have
  a librating resonance angle but a circulating angle with Venus and a
  significantly lower semi-major axis, putting it just outside the
  nominal co-orbital space with Venus, though it also has a high
  eccentricity.
\label{fig:venusea} }
\end{figure}

All of the previous known Venus co-orbital asteroids have high
eccentricities that have them cross the orbit of Earth and Mercury,
making them fairly unstable in the hundreds to few thousand year
time-scale range (Figure~\ref{fig:venusea}). All but one previously
known Venus co-orbital have absolute magnitudes fainter than 20 mags,
making them likely only a few hundred meters or smaller in size.

Atira/Apohele type asteroids are defined as objects that have orbits
completely interior to Earth's orbit (Nesvorny et al. 2024; Granvik et
al. 2018).  The relatively low eccentricity of 2026 LO4 makes it hard
to discover this type of rare asteroid as it always stays interior to
Earth's orbit and thus in the glare of the Sun. Asteroids interior to
Earth's orbit have begun to be found more readily with dedicated
twilight asteroid surveys that look near Venus' orbit (Pokorny et
al. 2020; Ye et al. 2020; Sheppard et al. 2022; Ip et al. 2022; Bolin
et al. 2022,2023,2025; Schwamb et al. 2023; Merritt et al. 2025). Here
we detail the discovery and characteristics of the first Atira
type asteroid in a Venus co-orbital resonance orbit.

\section{Observations and Discovery}

The Dark Energy Camera (DECam) on the NSF Blanco 4 meter telescope was
used for discovery. The DECam twilight asteroid survey detailed in
Sheppard et al. (2022) observes about every third night to survey for
asteroids interior to Earth's and Venus' orbit. DECam has 61 working
CCDs and about a 3 degree field-of-view. The r-band filter is used
with 1$\times$1 binning for a pixel scale of about 0.26 arcseconds per
pixel. Discovery images are obtained by taking two images of several
fields near Venus' orbit when the Sun is between about $-12$ to $-14$
degrees below the horizon, which is near the end of Nautical and
beginning of Astronomical twilight. More details on the survey and its
strategy can be found in Sheppard et al. (2022) as well as a paper in
preparation on the survey fields and discoveries since 2022.

2026 LO4 was found as a fast moving object of about 20.8 mags in two
35 second images taken during evening twilight with DECam on UT 2026
June 7. Its fast apparent motion near 150 arcseconds per hour in Right
Ascension suggested it might be very near Venus' orbital
distance. Venus was only within a few minutes in Right Ascension on
the sky, though over ten degrees away in Declination at the time of
discovery, suggesting this newly found asteroid could have significant
interactions with Venus. 2026 LO4 was recovered using 30 second
images in the r-band at the Magellan telescope on UT 2026 June 11
using the IMACS camera, which has 8 CCDs and pixel scale of 0.20
arcseconds per pixel. 2026 LO4 was further recovered several times
again using DECam during the evening twilight on the nights of UT June
13, 18, 19, 25, July 4, and September 27, giving the asteroid a
relatively well determined orbit.

Additional astrometric measurements were also obtained with the Las
Cumbres Observatory's 1 meter telescope in Sutherland, South Africa on
2026 June 17, and with the Las Cumbres Observatory's 2 meter Faulkes
Telescope South (FTS) in Siding Spring, Australia, on 2026 August
28. The images from FTS were obtained with the MuSCAT instrument, a
dichroic camera observing simultaneously in 4 photometric channels
(Sloan g, r, i, and z-bands). The object is clearly detected in the g,
r and i-bands, and therefore 3 independent astrometric positions could
be extracted from a single image dataset. All astrometric measurements
used in this work were extracted with respect to the Gaia DR3
catalog. For each position, astrometric uncertainties are computed
following the approach in Farnocchia et al. (2022), and include
contributions from both the object centroiding and the plate solution.

\section{Results and Discussion}

The newly found asteroid 2026 LO4 was announced with its discovery
and follow-up astrometry and observations on the Minor Planet
Electronic Circular MPEC 2026-XX (Sheppard et al. 2026). See
Table~\ref{tab:orbitalelements} for the basic orbital and physical
parameters of 2026 LO4. The semi-major axis ($\sim0.722$ au) and thus
orbital period ($\sim224$ days) were found to be very similar to those of
Venus. The eccentricity is low to moderate at about 0.19,
significantly lower than other known asteroids with semi-major axes
near Venus' orbit (Figure~\ref{fig:venusea}). This low eccentricity
means that, unlike other known co-orbitals of Venus, 2026 LO4 does
not cross the orbits of Earth or Mercury, potentially making 2026 LO4
more stable to planetary perturbations than other objects with
semi-major axes near Venus'. 2026 LO4 has a relatively large
inclination of about 25 degs, which further limits its interactions
with the terrestrial planets.

With an absolute magnitude of 19.0 mags and assuming a moderate albedo
of 10 percent, 2026 LO4 is about 600 meters in size. Depending on
2026 LO4's true albedo, this could make 2026 LO4 possibly the
largest known Venus co-orbital, with only asteroid (322756) 2001 CK32
having a similar absolute magnitude of around 19.2 mags.  All other
known Venus co-orbitals have absolute magnitudes fainter than 20 mag
and are thus likely significantly smaller than 2026 LO4 and 2001
CK32.

\begin{figure}
\epsscale{0.4}
\centerline{\includegraphics[totalheight=0.4\textheight]{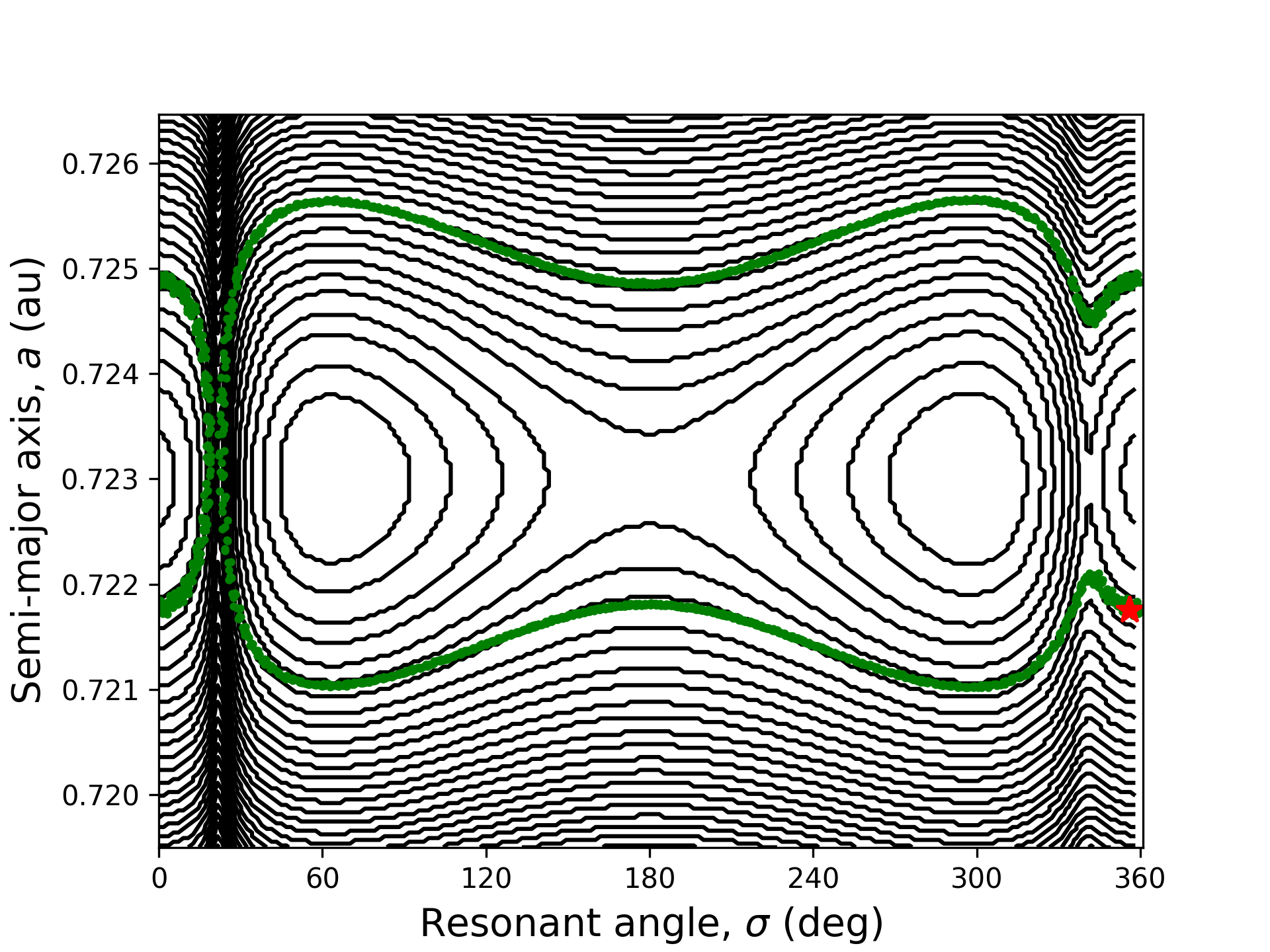}}
%\centerline{\includegraphics[totalheight=0.4\textheight]{Hamilton2026all.png}}
%\centerline{\includegraphics[totalheight=0.4\textheight]{Hamilton2026all2.png}}
%\vspace{-1.4in}
%\caption{ The dynamics of objects near Venus. Objects with semi-major
%  axes near Venus but not at the resonant angles of 0 (quasi-satellite
%  types), or 60 and 300 (Trojan types) degrees, are possible
%  co-orbitals with Venus in Horseshoe type orbits that travel between
%  the various stable points. Top Panel: The green points represent the
%  nominal evolution of 2026 LO4 over a thousand years in the past and
%  in the future, while the red star is the initial orbit at epoch MJD
%  61200. Bottom Panels: The level curves of the resonant Hamiltonian
%  for 2024 YM5 (left bottom panel) and 2026 EO (right bottom
%  panel). The filled red circles are the initial orbits with
%  corresponding uncertainties. The blue dots show 2024 YM5 in a
%  tadpole-quasi-satellite type resonance with Venus while the green
%  dots show a circulating orbit being just outside the resonance. 2026
%  EO appears to be outside a Venus resonance, with the green dots
%  showing no clear trend in the orbital evolution.
\caption{The dynamics of objects like 2026 LO4 near Venus. Objects
  with semi-major axes near 0.723 au and resonant angles near 60 and
  300 degrees are likely trapped in the Lagrangian regions of Venus
  and would be considered Trojans of Venus, of which no stable Trojan
  asteroids of Venus are known. Objects with semi-major axes near
  Venus and with a resonant angle near 0 degrees could be
  quasi-satellites of Venus. Objects with semi-major axes near Venus
  but not near the resonant angles of 0, 60 and 300 degrees are likely
  co-orbitals with Venus, such as Horseshoe type orbits that travel
  between the various stable points. The green points represent the
  nominal evolution of 2026 LO4 over a thousand years in the past
  and in the future, while the red star is the initial orbit at epoch
  MJD 61200 (see Table~\ref{tab:orbitalelements}).
\label{fig:dynamicshorse} }
\end{figure}

Figure~\ref{fig:dynamicshorse} shows the dynamics of objects near
Venus with respect to their resonant angle, obtained using a
semi-analytical model (Fenucci et al. 2026). The resonant angle is
defined as $\sigma = \lambda -\lambda_V$, where $\lambda$ and
$\lambda_V$ are the mean longitude of the asteroid and Venus,
respectively. Objects that have semi-major axes near Venus' semi-major
axis of around 0.723 au and a resonant angle near 60 and 300 deg may
be Trojan asteroids that are in the L4 and L5 Lagrangian
regions. Objects that have a semi-major axis near Venus and resonant
angle near 0 deg with Venus could be quasi-satellites.  2026 LO4 has
a semi-major axis just below Venus' and a resonant angle close to 0
deg, making it a candidate co-orbital with Venus. To better understand
the dynamics of 2026 LO4, we simulated the dynamics of 1000 orbital
clones with the \texttt{Mercury} orbital integration software, using
the Radau integrator with adaptive timestep (Chambers 1999). The
gravitational attractions of the Sun and the eight major planets from
Mercury to Neptune were included in the dynamical model, and their
initial conditions were retrieved from the JPL Ephemeris DE441. The
clones were generated using the six dimensional Gaussian distribution
with covariance equal to the covariance matrix of the orbit and mean
equal to the nominal orbit in order to fully cover the orbital
uncertainty region.

\begin{figure}
\epsscale{0.4}
\centerline{\includegraphics[width=0.8\textwidth]{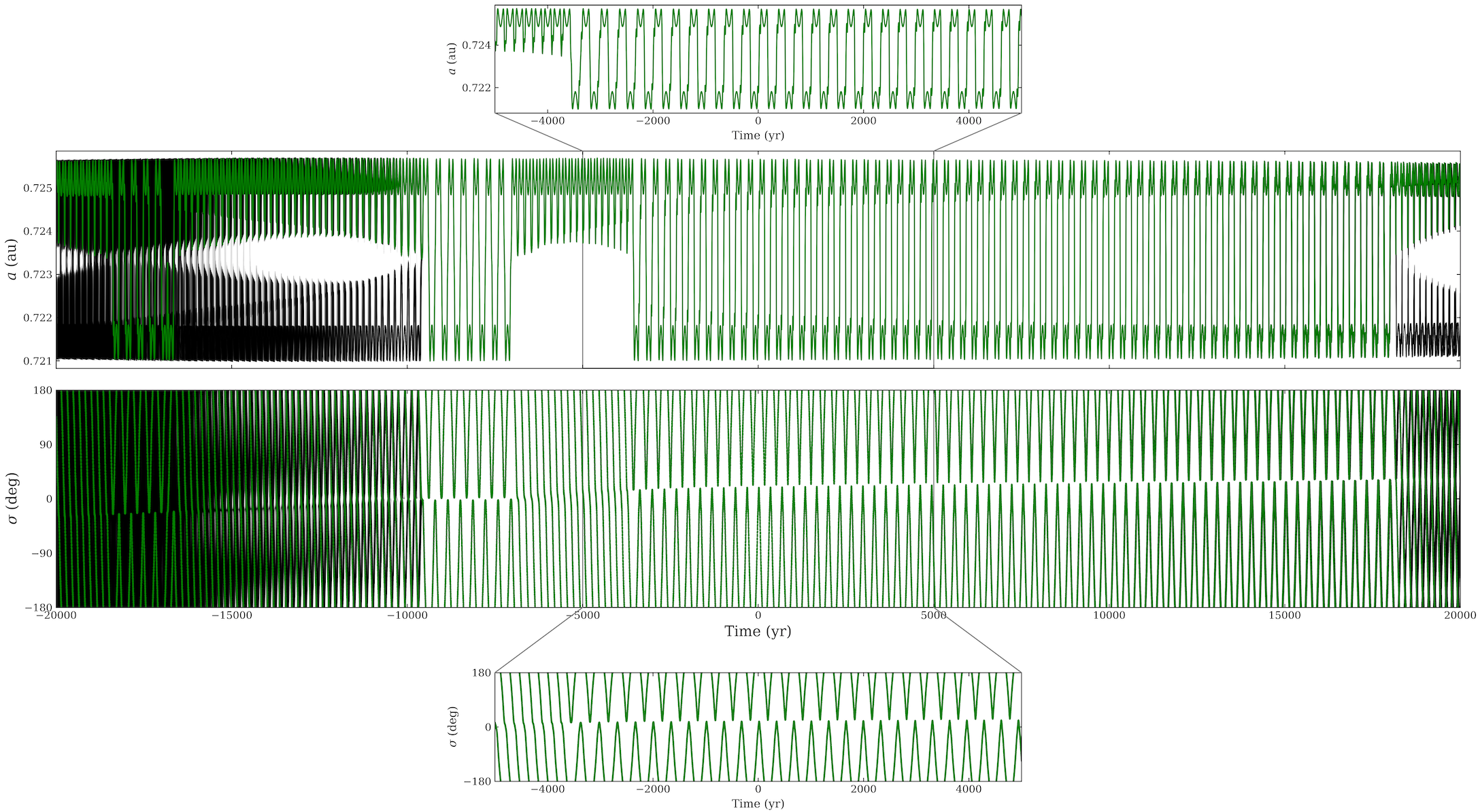}}
%\vspace{-1.4in}
\caption{Dynamics of 2026 LO4 over 20 kyrs in the past and in the
  future. The black curves represent the evolution of the 1000 orbital
  clones, while the green line is the evolution of the nominal
  orbit. Around the initial epoch, the clones are all in a
  horseshoe-quasi-satellite type orbit in which the resonance angle
  librates around 0 deg with an amplitude of almost 180 deg, with a
  period of about 350 years. The small insets show a magnification of
  the evolution of $a$ and $\sigma$ over $\pm5000$ years.
\label{fig:dynamicsorbit1} }
\end{figure}

Figure~\ref{fig:dynamicsorbit1} shows the evolution of the semi-major
axis ($a$) and the resonant angle ($\sigma$) over $\pm$20~000 years
from the reference epoch, with insets zooming on the interval between
$-$5~000 to 5~000 yrs. 2026 LO4 is currently in a
horseshoe-quasi-satellite state. The horseshoe-like dynamical
behaviour can be seen by the resonant angle for 2026 LO4 going from
the Lagrangian region to around 0 degrees and then librating by
turning back, unlike a circulating orbital object that is not in
co-orbital motion with Venus that would have its resonant angle go
through all angles in a linear trend in time and not librate. But,
unlike pure horseshoe type orbits, 2026 LO4 gets close to conjunction
with Venus passing through the 0 degree resonant angle before the
resonant angle librates, making this co-orbital motion a hybrid
horseshoe-quasi-satellite type orbit.

The libration between the resonance angle with Venus takes about 350
years to go through one cycle. The current horseshoe-quasi-satellite
state started around 4~000 years ago and it will last for about
another 17~000 years. Around 4~000 to 7~000 years ago the object
transitioned to a circulating sticking-type orbit, after which it
returned back to a horseshoe-quasi-satellite type.  Beyond about
10~000 years in the past and 17~000 years in the future, the current
uncertainty in the orbital parameters of 2026 LO4 do not allow a
deterministic identification of the co-orbital state, since it starts
to become randomized because of the combined effects of the
uncertainties in the initial orbit and the secular adiabatic dynamics
(Fenucci et al. 2022).

\begin{figure}
\epsscale{0.4}
\centerline{\includegraphics[width=0.8\textwidth]{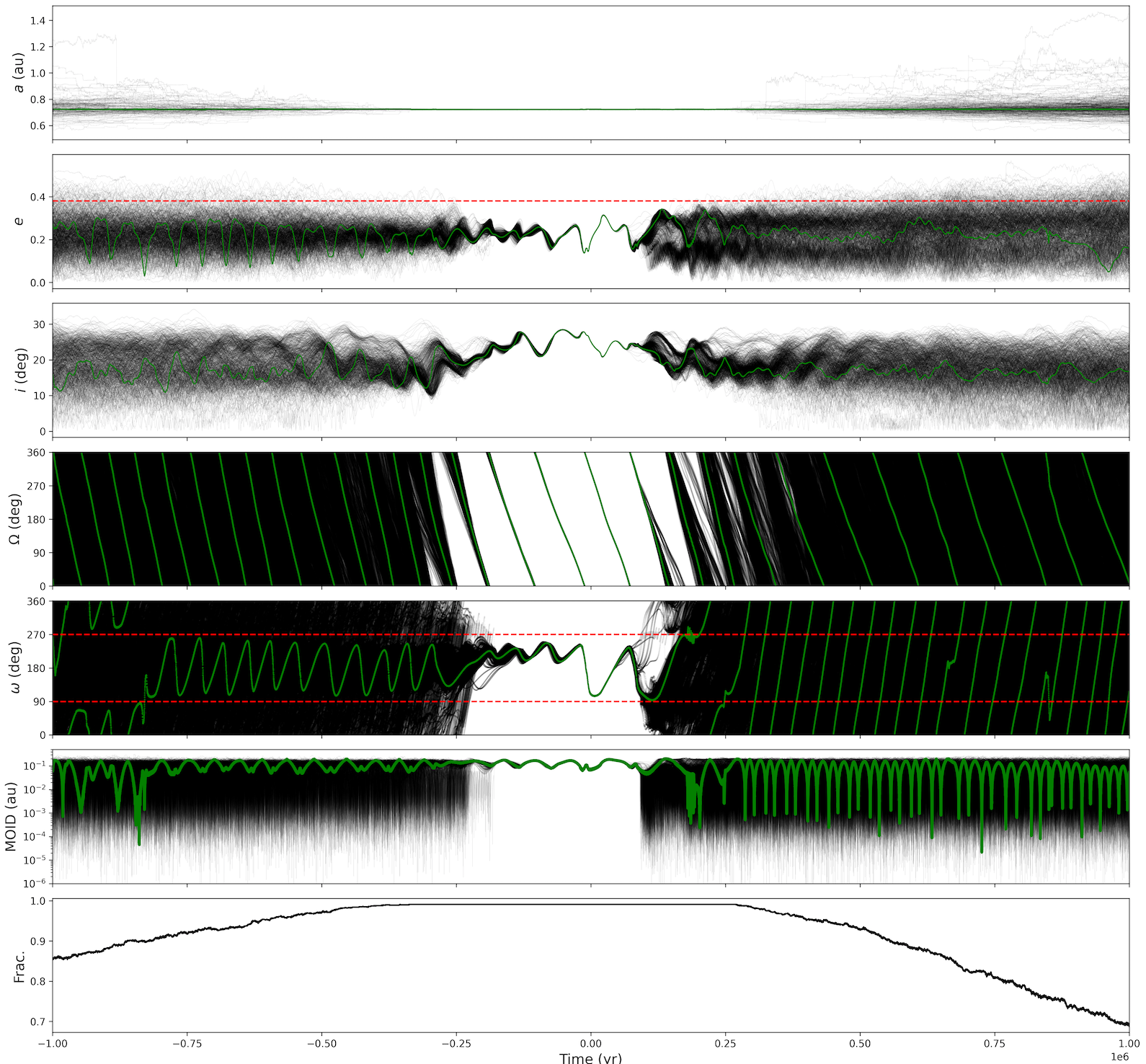}}
%\centerline{\includegraphics[angle=270,totalheight=0.4\textheight]{evol_10kyr.pdf}}
%\vspace{-1.4in}
\caption{Evolution of the orbital elements of 2026 LO4 over the past
  and the future 1 Myrs. Black curves represent the 1000 orbital
  clones, while the green curves represent the evolution of the
  nominal orbit. The red dashed line in the second row corresponds to
  eccentricity of 0.38, which is when Venus co-orbitals have an
  aphelion distance close to Earth's perihelion distance. The red
  dashed lines in the fifth row correspond to $\omega = 90, 270$ deg,
  which is where Venus co-orbitals are close to a Venus node-crossing
  configuration, which is where close approaches are possible, but not
  necessarily occurring. The sixth row is the evolution of the Venus
  MOID for the orbital clones. The seventh row represents the fraction
  of orbital clones which are still in the Venus co-orbital region,
  which shows the vast majority of clones are still likely Venus
  co-orbitals for over 1 Myrs backwards and forwards in time.}
  \label{fig:dynamicsorbit10} 
\end{figure}

To understand the behavior of the long-term dynamics, we extended the
simulations of 2026 LO4 to over 10 Myr in the past and in the
future. Figure~\ref{fig:dynamicsorbit10} shows the dynamical evolution
of the orbital clones over $\pm 1$ Myrs (black curves) and the nominal
orbit (green curve), centered on the present epoch. The figure shows
also the Minimum Orbit Intersection Distance (MOID) with Venus, and
the fraction of clones that remain in the Venus co-orbital region. We
defined the Venus co-orbital region as orbits with semi-major axis
between 0.707 au and 0.739 au (Pan \& Gallardo 2025).

% Secluar dynamics
The secular dynamics appears to be regular until 100 kyr in the
future, and for the past 200 kyr. The semi-major axis remains tightly
confined near Venus's value ($\sim$0.72 au) for most of the
integration, with a subset of clones diffusing to larger values toward
the integration endpoints as they escape the co-orbital region. The
eccentricity and inclination show coupled secular oscillations, with
the eccentricity of most clones remaining below the critical threshold
of 0.38, which would place them on a Earth-crossing orbit. The
argument of perihelion $\omega$ librates around 180 deg, with an
amplitude smaller than 90 deg, while the ascending node $\Omega$ is
always circulating. This is a classic signature of Kozai–Lidov
resonance coupled with the 1:1 mean-motion resonance of Venus.

The dynamical behavior we see for 2026 LO4, with $\omega$ librating
around 180 deg while $\Omega$ circulates, appears to be similar to the
secular dynamics of coorbiting objects at large eccentricity and
inclination that was studied by Namouni (1999) in the context of the
three-body problem. In Namouni (1999), orbits librating around the
Kozai-type resonances at $\omega$ = 0 or 180 deg undergo transitions
between circulating orbits and the mixed horseshoe-quasi-satellite
orbits, which is similar to the transitions seen for 2026 LO4.  This
transition appears to be driven by the secular evolution in
eccentricity and $\omega$ which, by changing the level curves of the
averaged resonant Hamiltonian, forces the guiding center to cross the
separatrix as seen in Saillenfest (2020) and Fenucci et al. (2022). We
note Namouni (1999) also identified crossings of other planets’ orbits
as the main source of instability to such configurations, consistent
with the extended stability we find for 2026 LO4, which does not
currently cross the orbits of Earth or Mercury.

% Chaotic secular dynamics 
Outside of the $(-200, 100)$ kyr interval, the dynamics significantly
randomize, and the orbital elements show a large dispersion. In
particular, at about 100 kyr the clones approach $\omega = 90$ deg,
which is where node-crossing with the orbit of Venus can occur and,
thus, close approaches are possible. This is also confirmed by the
evolution of the Venus MOID, where about 40\% of the clones have a
MOID smaller than 0.01 au at this epoch, with some values as small as
$10^{-6}$ au.

% Stability in Venus co-orbital region
Despite the randomization of the dynamics and the occurrence of low
MOID values, the semi-major axis still remains consistent with the
Venus co-orbital region until some 250 kyr in the future, and for the
past 300 kyr (see row seven of Fig.~\ref{fig:dynamicsorbit10}). This
means that either close approaches with Venus do not actually occur,
or that they are too weak to destabilize the semi-major axis
significantly. The majority of the clones (over 70\%) still remain
stable after 1 Myr of dynamical evolution. In conclusion, long-term
numerical simulations show that 2026 LO4 was likely a co-orbital
companion of Venus for the last 300 kyr and it will likely remain so
for at least the next 250 kyr, with a high probability to stay in the
Venus co-orbital region for more than 1 Myr. This timespan is much
longer than most other Venus co-orbital objects, that are stable only
for hundreds to a few thousand years (Carruba et al. 2025a).
%In about 1 Myr, the
%argument of perihelion of 2026 LO4 will be near 90 degrees, at which
%point close encounters with Venus may occur, and the orbit could
%change significantly around this time
%(Figure~\ref{fig:dynamicsorbit10}).

The extended simulations to $\pm$10 Myr show that half of the clones
will have left the Venus co-orbital region after $\sim$1.5 Myr in the
future and $\sim$2.5 Myr in the past, and 80\% have left after $\sim$4
Myr and $\sim$6 Myr, respectively. A residual fraction of $\sim$10\%
(past) and $~$6\% (future) remains in the Venus co-orbital region at
$\pm$10 Myr, although the inclusion of the Yarkovsky effect in the
dynamical model could slightly change these numbers (Fenucci \&
Novakovi\'c 2021).  These results suggest that 2026 LO4 is not
primordial to this region, but was implanted some 1 Myrs ago through
dynamical processes.

%2026 LO4 is relatively stable to strong Venus perturbations because
%the current orbit has a high inclination and an argument of perihelion
%which is far from Venus orbit-crossing, keeping it relatively distant
%from Venus when the two objects are nearest each other in their
%orbits.  This allows 2026 LO4 to have a lower eccentricity than other
%Venus co-orbitals, which may need the higher eccentricity to keep them
%relatively stable and distant from Venus. %Additional epochs of
%observations of 2026 LO4 will better refine its orbit, at which time
%numerical simulations might allow one to better determine the
%stability of 2026 XXX beyond 1 Myrs. %The current observations are of

\subsection{Other Possible New Venus Co-orbitals: 2024 YM5 and 2026 EO}

\begin{figure}
\includegraphics[width=0.48\textwidth]{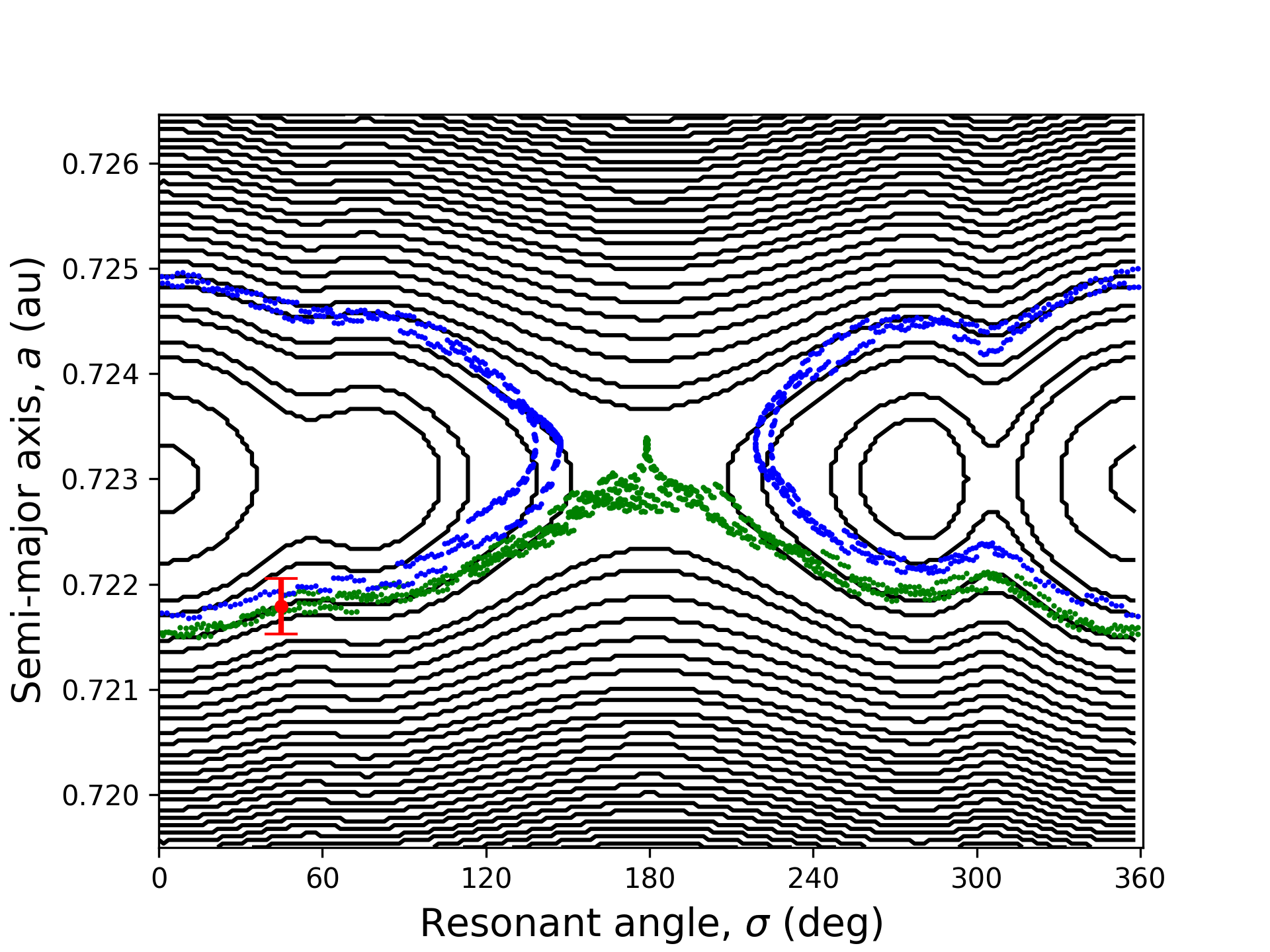}
\includegraphics[width=0.48\textwidth]{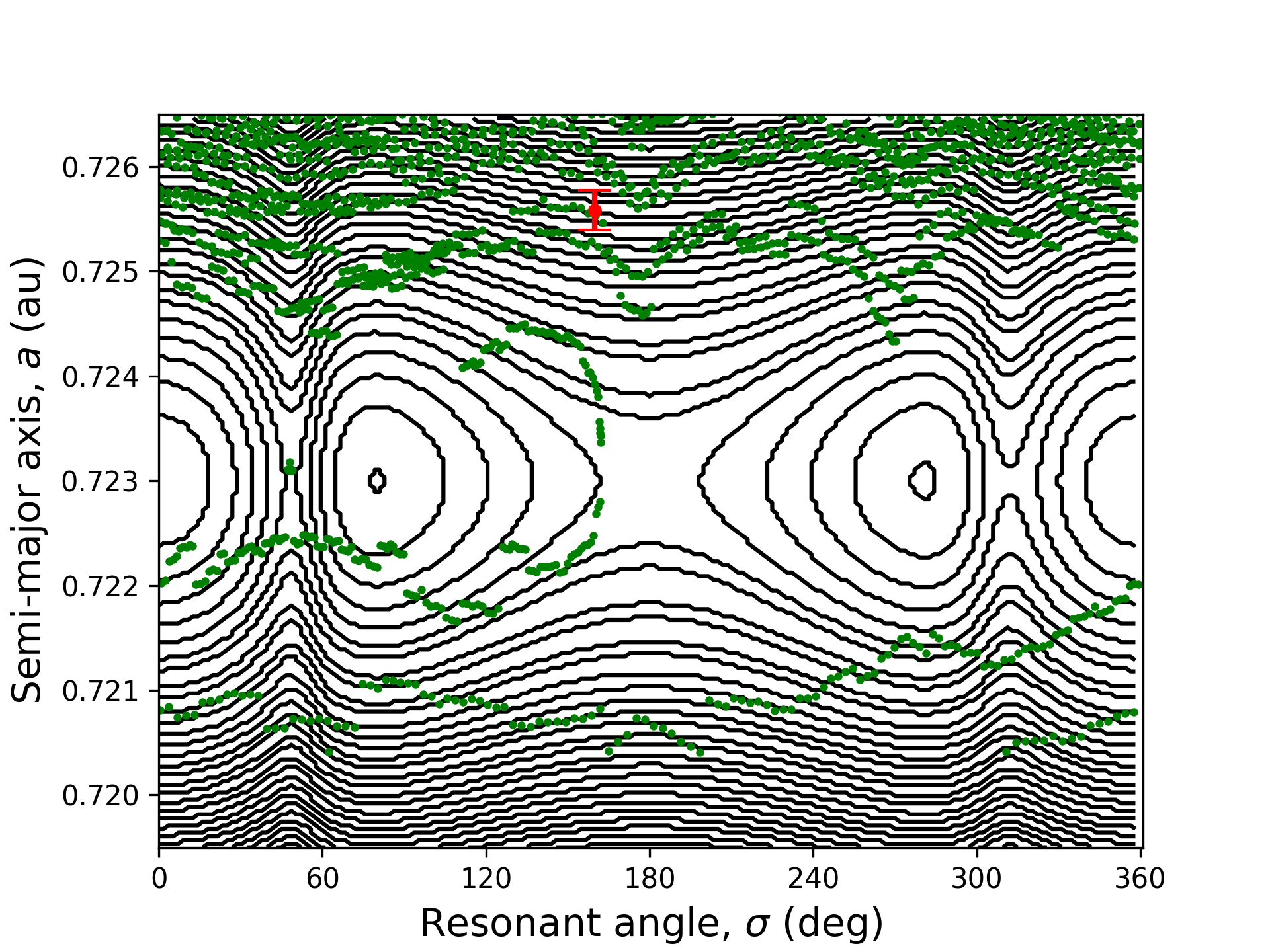}
\caption{The level curves of the resonant Hamiltonian for possible
  newly discovered Venus co-orbitals 2024 YM5 (left panel) and 2026 EO
  (right panel). The filled red circles are the initial $a$ and
  $\sigma$, together with the corresponding uncertainties. 2024 YM5
  has two main possible orbits compatible with the orbit
  uncertainties. The blue dots show 2024 YM5 in a
  tadpole-quasi-satellite type resonance with Venus while the green
  dots show a circulating orbit being just outside the resonance. 2026
  EO appears to be outside a Venus resonance, with the green dots
  showing the initial orbit with no clear trend in the orbital
  evolution.}
  \label{fig:orbitsothers} 
\end{figure}

2024 YM5 and 2026 EO are recently discovered asteroids with near Venus
like semi-major axes but are not in the current literature as possible
Venus co-orbitals (Herman et al. 2024, Fuls et al. 2026). Both are
likely very small asteroids of only a few tens of meters in size and
have relatively short arcs of only 8 and 20 days, respectively, making
their orbital parameters uncertain. These possible newly
discovered Venus co-orbitals will be very hard to recover anytime soon
as their small size makes them very faint most times and only
efficiently observable when they pass very close to Earth, as they did
at their discovery epochs. 2024 YM5 and 2026 EO both have high
eccentricities and cross Earth's orbit. Figure~\ref{fig:orbitsothers}
shows that 2024 YM5 may be in a tadpole-quasi-satellite type orbit
with Venus. Numerical orbital simulations of 2024 YM5 shows many
clones do have a resonance angle that likely librates with Venus on
about a 500 year time-scale, though some clones show no librating
resonance with Venus. At 0.722 au, the semi-major axis of 2024 YM5
appears to be in the nominal range of the other Venus co-orbitals and
within about one thousandths of an au from Venus, which suggests 2024
YM5 is more likely than not a Venus co-orbital.
Figure~\ref{fig:orbitsothers} shows 2026 EO appears to be just outside
any orbital resonances with Venus. In numerical simulations, 2026 EO
shows mostly circular resonant angles with respect to Venus, and thus
2026 EO is likely not currently a Venus co-orbital.

\section{Conclusions and Summary}

The asteroid 2026 LO4 was found near Venus in Right Ascension on the
sky but over ten degrees away in Declination. It was discovered in
evening twilight using the Dark Energy Camera (DECam).  Recovery with
the Magellan telescope and again over several months currently give
2026 LO4 almost a 4 month observational arc. 2026 LO4 is an Atira
type asteroid that has a high inclination 25.1 deg orbit that stays
completely interior to Earth's orbit. The semi-major axis of 0.722 au
was found to be very similar to Venus' with a low to moderate
eccentricity of 0.19. Numerical simulations show that 2026 LO4 is in
a horseshoe-quasi-satellite resonance configuration with Venus that
takes about 350 years to complete one libration cycle that goes
through both Lagrangian regions and just crosses the zero resonance
degree angle with Venus before librating back. It is the first known
Venus co-orbital with a low to moderate eccentricity that does not
cross the orbits of Mercury or Earth, likely making it more stable
than other known Venus co-orbitals. 2026 LO4 has been a Venus
co-orbital for at least the past 300,000 years and will continue to be
a Venus co-orbital for at least another 250,000 years, but could be a
stable Venus co-orbital for well over 1 Myrs. Further observations of
2026 LO4 are needed to better predict the orbital stability of 2026
LO4 into the distant future, as when its argument of perihelion is
near 90 deg in a few 100 kyr, close encounters with Venus are
possible, but may not be significant in destabilizing 2026 LO4 from
its current Venus co-orbital configuration. Over 70\% of simulated
clones are still likely in a Venus co-orbital state after 1 Myrs.

With an apparent magnitude of 20.8 mags and absolute magnitude of 19.0
mags, 2026 LO4 is about 600 meters in size assuming a moderate
albedo.  Depending on its true albedo, 2026 LO4 could be the largest
known Venus co-orbital. This relatively large asteroid has gone
undetected to date because it spends all of its time interior to
Earth's orbit and thus in the glare of the Sun.

Two other recently discovered asteroids have been found to have near
Venus semi-major axes; 2024 YM5 and 2026 EO.  Both are probably only a
few tens of meters in size, have only short observational arcs and
have high eccentricities that have them crossing Earth's and Mercury's
orbits.  2024 YM5 seems likely to be a Venus co-orbital in a
tadpole-quasi-satellite type orbit while 2026 EO does not, but both
need further observations to better determine their orbits and Venus
co-orbital status.

\section*{Acknowledgments}

This project used data obtained with the Dark Energy Camera (DECam),
which was constructed by the Dark Energy Survey (DES)
collaboration. Funding for the DES Projects has been provided by the
DOE and NSF (USA), MISE (Spain), STFC (UK), HEFCE (UK), NCSA (UIUC),
KICP (U. Chicago), CCAPP (Ohio State), MIFPA (Texas A\&M), CNPQ,
FAPERJ, FINEP (Brazil), MINECO (Spain), DFG (Germany) and the
Collaborating Institutions in the Dark Energy Survey, which are
Argonne Lab, UC Santa Cruz, University of Cambridge, CIEMAT-Madrid,
University of Chicago, University College London, DES-Brazil
Consortium, University of Edinburgh, ETH Zürich, Fermilab, University
of Illinois, ICE (IEEC-CSIC), IFAE Barcelona, Lawrence Berkeley Lab,
LMU München and the associated Excellence Cluster Universe, University
of Michigan, NSF NOIRLab, University of Nottingham, Ohio State
University, OzDES Membership Consortium, University of Pennsylvania,
University of Portsmouth, SLAC National Lab, Stanford University,
University of Sussex, and Texas A\&M University. Based on observations
at NSF Cerro Tololo Inter-American Observatory, NSF NOIRLab (NOIRLab
Prop. ID 2021B-0909; PI: S. Sheppard), which is managed by the
Association of Universities for Research in Astronomy (AURA) under a
cooperative agreement with the U.S. National Science Foundation.  The
work of KB is supported by NOIRLab, which is managed by the
Association of Universities for Research in Astronomy (AURA) under a
cooperative agreement with the U.S. National Science Foundation. This
work was supported by a Gemini Science Fellowship awarded by the
Gemini Observatory, which is operated by the Association of
Universities for Research in Astronomy, inc. (AURA), under cooperative
agreement with the NSF on behalf of the Gemini partnership.  This
paper includes data gathered with the 6.5 meter Magellan Telescopes
located at Las Campanas Observatory, Chile.  DT acknowledges support
from NASA 80NSSC21K0807.  SS and AT acknowledge support provided by
NASA's Planetary Science Division for Near Earth Object Observations
and Yearly Opportunities for Research in Planetary Defense with NASA
award number 80NSSC24K0443.

\clearpage

\newpage

\clearpage

%\documentstyle [aj_pt4]{article}    % Specifies the document style.

%\begin{document}

\begin{center}
\begin{deluxetable}{lccccccccc}
%\small
\tablenum{1}
\tablewidth{6.5 in}
\tablecaption{Parameters of 2026 LO4 \label{tab:orbitalelements}}
\tablecolumns{10}
\tablehead{
\colhead{Name}  &  \colhead{$a$} & \colhead{$e$}  & \colhead{$i$} & \colhead{$\Omega$} & \colhead{$\omega$} & \colhead{Epoch} & \colhead{$\ell$}  & \colhead{Dia}  & \colhead{$H$} \\ \colhead{} & \colhead{(au)}  & \colhead{} &\colhead{(deg)} & \colhead{(deg)} &\colhead{(deg)} & \colhead{(MJD)} & \colhead{(deg)} & \colhead{(m)}  & \colhead{(mag)} }  
\startdata
2026 LO4   & $0.72175934$      & $0.19447411$        & $25.096501$       &  $307.942039$     & $110.229449$    &  61200.0   &  $109.197349$    & 600     & 19.0 \\
            & $\pm 4.00 \times 10^{-7}$  & $\pm 7.57 \times 10^{-7}$    & $\pm 2.60 \times 10^{-5}$    &  $\pm 1.35 \times 10^{-4}$   & $\pm 2.25 \times 10^{-4}$  &            &  $\pm 2.82 \times 10^{-4}$  &         & $\pm 0.2$ \\
\enddata
\tablenotetext{}{Keplerian orbital elements of 2026 LO4 computed with the Aegis software (Fenucci et al. 2024a). Errors refer to the formal 1$\sigma$ marginal uncertainties. Quantities are the semi-major axis ($a$), eccentricity ($e$), inclination ($i$), longitude of the ascending node ($\Omega$), argument of perihelion ($\omega$), mean anomaly ($\ell$) and absolute magnitude ($H$). The Diameter (Dia) estimate assumes a moderate albedo of 0.10.  Uncertainties are the number of significant digits if no formal error is present.}
\end{deluxetable}
\end{center}

% magnitude, size

%\end{document}             % End of document.

  %\label{tab:orbitalelements} % orbital elements

\newpage

\newpage

\begin{references}

\reference{Bol22} Bolin, B, , Ahumada, T., Dokkum, P., Fremling, C., Granvik, M., Hardegree-Ullman, K., Harikane, Y., Purdum, J., Serabyn, E., Southworth, J. \& Zhai, C. 2022, MNRAS Letters, 517, L49
  
\reference{Bol23} Bolin, B., Ahumada, T., Dokkum, P., Fremling, C., Hardegree-Ullman, K., Purdum, J., Serabyn, E. \& Southworth, J. 2023, Icarus, 394, 115442. 
  
\reference{Bol25} Bolin, B., Masci, F., Coughlin, M. et al. 2025, Icarus, 425, 116333.

\reference{Car24} Carruba, V., Morais, M., Maurao, D. et al. 2024, Res. Notes AAS, 8, 213. 

\reference{Car25a} Carruba, V., Di Ruzza, S., Carita, G. et al. 2025a, Icarus, 433, 116508.

\reference{Car25b} Carruba, V., Sfair, R., Araujo, NR. et al. 2025b, A\&A, 699, A86.
  
\reference{Car26} Carruba, V., Sfair, R. \& Winter, O. 2026, A\&A, 706, L9.

\reference{Cham97} Chambers J. 1999, MNRAS, 304, 793.

\reference{del17} de la Fuente Marcos, C. \& de la Fuente Marcos, R. 2017, Res. Notes AAS, 1, 3.

\reference{Far21} Farnocchia, D., Reddy, V., \& Bauer, J. 2022, PSJ, 3, 156.

\reference{Fen21} Fenucci M., Novakovi{\'c} B., 2021, AJ, 162, 227..

\reference{Fen22} Fenucci M., Gronchi G.~F., \& Saillenfest M. 2022, CeMDA, 134, 23.

\reference{Fen24} Fenucci M., Faggioli L., Gianotto F. et al. 2024, CeMDA, 136, 58.

\reference{Fen26} Fenucci M., Rodr{\'\i}guez {\'O}., Saillenfest M., \& Faggioli L. 2026, CeMDA, 138, 28. 

\reference{Ful26} Fuls, D., Carvajal, D., Fay, D. et al. 2026,  Minor Planet Electronic Circular, MPEC 2026-E63.

\reference{Gra18} Granvik, M., Morbidelli, A., Jedicke, R., Bolin, B., Bottke, W., Beshore, E., Vokrouhlikcy, D., Nesvorny, D. \& Michel, P. 2018, Icarus, 312, 181.

\reference{Her24} Herman, J., Lowe, T., Minguez, P. et al. 2024, Minor Planet Electronic Circular, MPEC 2024-Y160.

\reference{Ip22} Ip, W., Masci, F., Ye, Q. et al. 2022, ApJ, 935, 6.

\reference{Mer25} Merritt, S., Fedorets, G., Schwamb, M. et al. 2025, AJ, 170, 100.

\reference{Mik04} Mikkola, S., Brasser, R., Wiegert, P. \& Innanen, K. 2004, MNRAS, 351, L63.

\reference{Mor06} Morais, M. \& Morbidelli, A. 2006, Icarus, 185, 29.

\reference{Nam99} Namouni, F. 1999, Icar, 137, 293. 

\reference{Nes24} Nesvorny, D., Vokrouhlicky, D., Shelly, F. et al. 2024, Icarus, 411, 115922.

\reference{Pan25} Pan, N. \& Gallardo, T. 2025, Celestial Mech. Dyn. Astron., 137, A2.

  
\reference{Pok20} Pokorny, P., Kuchner, M. \& Sheppard, S. 2020, PSJ, 1, 47.

\reference{Sch23} Schwamb, M., Jones, L., Yoachim, P. et al. 2023, ApJS, 266, 22.

\reference{She09} Sheppard, S. \& Trujillo, C. 2009, Icarus, 202, 12.

\reference{She22} Sheppard, S., Tholen, D., Pokorny, P. et al. 2022, AJ, 164, 168.

\reference{She26} Sheppard, S., et al. 2026, MPEC-XX.

\reference{Ye20} Ye, Q., Masci, F., Ip, W. et al. 2020, AJ, 159, 70.

\end{references}
\end{document}